%% file: MAIN.tex
\documentclass[conference,doublecolumn,10pt]{IEEEtran}

\usepackage{pgfplots}
\pgfplotsset{compat=newest}

\definecolor{matlabblue}{rgb}{0,0.447,0.741}
\definecolor{matlabred}{rgb}{0.85,0.325,0.098}
\definecolor{matlabgreen}{rgb}{0.466,0.674,0.188}

\usepackage{soul}

\IEEEoverridecommandlockouts
\makeatletter

\def\endthebibliography{%
\def\@noitemerr{\@latex@warning{Empty `thebibliography' environment}}%
\endlist
}
\makeatother
\usepackage{cite}
\usepackage{amsmath,amssymb,amsfonts,amsthm}
\usepackage{setspace}
\usepackage{algorithm}
\usepackage{algpseudocode}

\usepackage{graphicx}
\usepackage{textcomp}
\usepackage{makecell}
\def\BibTeX{{\rm B\kern-.05em{\sc i\kern-.025em b}\kern-.08em
	T\kern-.1667em\lower.7ex\hbox{E}\kern-.125emX}}

\usepackage{amssymb} 
\usepackage{setspace}
\usepackage{multirow}
\usepackage{comment}
\usepackage{tabularx}
\usepackage{booktabs}
\usepackage{graphicx}
\usepackage{subcaption}
\usepackage[colorinlistoftodos]{todonotes}
\usepackage{tikz}
\usetikzlibrary{arrows.meta, positioning}
\usepackage[hidelinks]{hyperref}

\usepackage{array}
\newcolumntype{P}[1]{>{\centering\arraybackslash}p{#1}}
\newcolumntype{M}[1]{>{\centering\arraybackslash}m{#1}}

\newcolumntype{L}{>{\centering\arraybackslash}m{4.5cm}}
\newcolumntype{K}{>{\centering\arraybackslash}m{2cm}}
\newcolumntype{R}{>{\centering\arraybackslash}m{4.5cm}}

\input{glossaries.tex}

\glsdisablehyper

\allowdisplaybreaks

\begin{document}
\bstctlcite{IEEEexample:BSTcontrol}

\title{Impact of Joint Reciprocity Calibration Errors on Backscatter
Communication in Distributed MIMO\vspace{-10pt}

\thanks{The work was supported in part by the Swedish Research Council (VR), in part by the Knut and Alice Wallenberg (KAW) Foundation, and in part by Excellence Center at Linköping - Lund in Information Technology (ELLIIT).}}

\author{Ahmet Kaplan, Diana P. M. Osorio, and Erik G. Larsson\vspace{-10pt}}

\maketitle
\glsresetall

\begin{abstract}
This paper investigates how joint reciprocity calibration errors degrade coherent beamforming gain and direct-link interference suppression in a distributed antenna system serving a passive backscatter device.
A signal model incorporating phase calibration uncertainty is developed, assuming that
the reciprocity calibration takes place by bidirectional over-the-air measurements between
the access points. The resulting backscatter communication performance is analyzed under different access point partitioning strategies and calibration measurement topologies. In addition, a closed-form beamforming solution is designed, where the transmit precoder suppresses direct-link interference, and the receive combiner reduces the impact of calibration errors.
The results highlight the need for jointly designed robust access point partitioning and beamforming strategies for backscatter communication under phase calibration imperfections.
\end{abstract}

\begin{IEEEkeywords}
Access point partitioning, backscatter, calibration errors, distributed antennas, reciprocity calibration.
\vspace{-6pt}
\end{IEEEkeywords}

\glsresetall

\section{Introduction}
With the rapid growth of Internet-of-Things devices, there is an increasing demand for low-cost solutions. \Gls{bc} offers a promising solution for battery-free and energy-efficient Internet-of-Things communications. 

A typical \gls{bc} system consists of a \gls{bde}, a \gls{ce}, and a reader. The \gls{bde} is a low-cost device with no active RF front-end. Instead, it transmits information by reflecting incoming RF signals generated by the \gls{ce} \cite{kimionis2014increased}. Specifically, the \gls{bde} encodes its information into the reflected signal by changing its antenna impedance, thereby altering its reflection coefficient.
The reader then receives and decodes the reflected signal~\cite{gu2024breaking, jiang2023backscatter}. 

Despite its high energy efficiency, BackCom suffers due to the strong direct-link interference from CE to the reader, and the double path-loss affecting the backscattered signal \cite{biswas2021direct,kaplan2023direct}. 
As a result, interference can dominate the received backscatter signal, increasing quantization error and driving the reader’s analog-to-digital converters into the nonlinear region.

Recent studies show that natural solutions to these problems are to integrate bistatic \gls{bc} into a distributed \gls{mimo} architecture and utilize coherent beamforming~\cite{galappaththige2024cell, kaplan2025joint, kaplan2026experimental}. 
In a distributed deployment, bistatic BackCom enables multiple antennas to cooperatively operate as CEs and readers. Such cooperation can enhance energy focusing toward the BD, interference suppression, and receive diversity by the joint design of beamforming and \gls{ap} role assignment as CEs and readers \cite{kaplan2025joint, kaplan2026experimental}.

\subsection{Motivation}
Distributed antennas are typically driven by independent local oscillators, leading to synchronization challenges. These oscillators generate carrier signals that accumulate frequency and phase offsets over time due to drift and instability, thereby degrading the coherent beamforming gain and reducing the efficiency of direct-link interference cancellation. To enable coherent transmission and reception, reciprocity-based over-the-air calibration can be employed \cite{larsson2024massive}. 
However, practical calibration is imperfect due to noise, hardware impairments, and the allocated calibration resources. As a result, residual phase errors among \glspl{ap} remain and may vary over time.

These calibration errors are particularly critical in BackCom, 
where coherent beamforming is required to focus energy on the BD and to mitigate strong interference. Even small phase mismatches can significantly degrade beamforming gain, interference suppression capability, and combining performance. Furthermore, partitioning \glspl{ap} into CEs and readers introduces an additional trade-off under imperfect calibration.
Therefore, we investigate the impact of reciprocity calibration errors on the BackCom performance in distributed networks.

\subsection{Related Work}
Reciprocity calibration for distributed \gls{mimo} systems has been widely studied
\cite{larsson2024massive, balan2013airsync,rogalin2014scalable,chen2017distributed,vieira2021reciprocity,nissel2022correctly,kim2022gradual,larsson2023phase,ganesan2023beamsync,cao2023experimental}. Specifically, \cite{chen2017distributed,cao2023experimental,balan2013airsync} propose calibration algorithms and provide experimental validation.  
In \cite{vieira2021reciprocity}, a beam-sweeping procedure for bidirectional measurements among \glspl{ap} together with a maximum-likelihood estimator is proposed. In \cite{kim2022gradual}, a gradual calibration strategy for distributed \gls{mimo} is introduced to reduce calibration overhead. 
The works in \cite{nissel2022correctly} and \cite{larsson2023phase} address some misconceptions in the literature and provide a more accurate formulation for calibration. Furthermore,
\cite{larsson2024massive} analyzes the performance of different calibration protocols, including global and local calibrations. The work in \cite{Ueda2026Optimal} compares global and local reciprocity calibration in multi-user distributed MIMO.

To the best of our knowledge, the impact of reciprocity calibration errors on \gls{bc} in distributed \gls{mimo} systems has not been studied. In particular, it is unclear how calibration errors influence coherent energy focusing, interference suppression, and the partitioning of \glspl{ap} into CEs and readers.

\textbf{Our Contribution:} The main contributions are  as follows:
\begin{itemize}
    \item We provide a comprehensive analysis of the impact of phase calibration errors on the \gls{sinr} of \gls{bc} in distributed \gls{mimo} systems.

    \item We design a receive combiner that exploits the calibration error statistics to mitigate their impact and improve performance.
    
    \item We investigate how \glspl{ap} should be partitioned into CEs and readers under calibration errors.
    
    \item We evaluate the performance trade-offs among different calibration topologies and calibration strategies.
\end{itemize}

\begin{figure}[tbp]
  \centering
  \includegraphics[width=0.7\columnwidth]{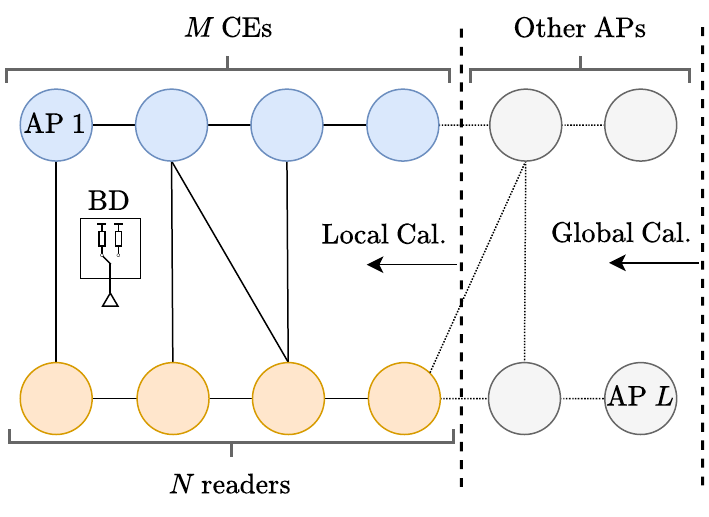}
  \vspace{-5pt}
  \caption{Global versus local calibration. Lines between nodes denote pairwise calibration measurements. Dotted lines are excluded from local calibration but included in global calibration.
  }
  \label{fig:global_vs_local}
\end{figure}

\section{System Model}
The system consists of \(L\) single-antenna \glspl{ap}, of which \(M\) act as CEs and \(N\) as readers serving a single-antenna BD, with \(M+N\leq L\), as shown in Fig.~\ref{fig:global_vs_local}. The remaining APs do not participate in BackCom and are allocated to other users or services.
All \glspl{ap} are connected to a central processing unit, and the \glspl{ce} and readers are jointly calibrated for reciprocity. The effective channels between network entities and the details of the channel parameters are given in Tables \ref{tab:channels} and  \ref{tab:dimensions}, respectively. The following relations hold:
\begin{equation}
\begin{aligned}
    \mtr{H}{R,C}^\trp &= \mtr{T}{R} \mtr{R}{R}^{-1} \mtr{H}{C,R} \mtr{R}{C} \mtr{T}{C}^{-1} \\    
     \mtr{h}{R,B}\mtr{h}{B,C}^\trp &= \mtr{T}{R} \mtr{R}{R}^{-1} \bh_\text{B,R} \mtr{h}{C,B}^\trp \mtr{R}{C} \mtr{T}{C}^{-1}.
\end{aligned}
\end{equation}
The RF-chain gains are defined as 
\begin{equation}\label{eq:rf_chain_responses}
\begin{aligned}
\mtr{T}{C} &= 
\operatorname{diag}\!\left(
e^{-j t_{\text{C},1}}, \ldots, e^{-j t_{\text{C},M}}
\right), \\
\mtr{R}{C} &= 
\operatorname{diag}\!\left(
e^{j r_{\text{C},1}}, \ldots, e^{j r_{\text{C},M}}
\right), \\
\mtr{T}{R} &= 
\operatorname{diag}\!\left(
e^{-j t_{\text{R},1}}, \ldots, e^{-j t_{\text{R},N}}
\right), \\
\mtr{R}{R} &= 
\operatorname{diag}\!\left(
e^{j r_{\text{R},1}}, \ldots, e^{j r_{\text{R},N}}
\right),
\end{aligned}
\end{equation}
where $e^{-jt_{\text{C},m}}$ and $e^{jr_{\text{C},m}}$ denote the transmit and receive
RF chain responses of the $m$th CE, and 
$e^{-jt_{\text{R},n}}$ and $e^{jr_{\text{R},n}}$ denote the transmit and receive
RF chain responses of the $n$th reader, where $m \in \mathcal{C} = \{1,\dotsc, M\}$ and $n \in \mathcal{R} = \{1,\dotsc,N\}$. 
Note that the amplitudes of the RF-chain responses are typically more stable than their phases, which are affected by oscillator drift \cite{nissel2022correctly}. We therefore assume that amplitude mismatches have been compensated and model each response in~\eqref{eq:rf_chain_responses} as having unit magnitude.

\section{Reciprocity Calibration}\label{sec:reciprocity_calb}
We assume reciprocity calibration is applied and the calibration coefficients $\mtr{R}{C} \mtr{T}{C}^{-1} = \diag{\{e^{j(t_{C,m}+r_{C,m})}\}_{m\in\mathcal{C}}}$ and $\mtr{T}{R} \mtr{R}{R}^{-1} = \diag{\{e^{-j(t_{R,n}+r_{R,n})}\}_{n\in\mathcal{R}}}$ are estimated.
Then, reciprocity-based beamforming uses $\mtr{H}{R,C}$, $\mtr{h}{B,C}\mtr{h}{R,B}^\trp$, and the calibration coefficients in the beamforming design. 

\begin{table}[tbp]
\centering
\caption{Effective channels between network entities.}\vspace{-5pt}
\label{tab:channels}
\scriptsize
\renewcommand{\arraystretch}{1.15}

\resizebox{\columnwidth}{!}{%
\begin{tabular}{|c|c|c|c|}
\hline
From/To & CEs & Readers & BD \\ 
\hline

CEs 
& $-$ 
& $\mtr{H}{C,R}=\mtr{R}{R}\mtr{H}{D}\mtr{T}{C}$ 
& $\mtr{h}{C,B}^{\trp}=\bhc^{\trp}\mtr{T}{C}$ \\

\hline

Readers 
& $\mtr{H}{R,C}=\mtr{R}{C}\mtr{H}{D}^{\trp}\mtr{T}{R}$ 
& $-$ 
& $\mtr{h}{R,B}^{\trp}=\bhr^{\trp}\mtr{T}{R}$ \\

\hline

BD 
& $\mtr{h}{B,C}=\mtr{R}{C}\bhc$ 
& $\mtr{h}{B,R}=\mtr{R}{R}\bhr$ 
& $-$ \\

\hline
\end{tabular}%
}
\end{table}

\begin{table}[tbp]
\centering
\caption{Dimensions and definitions of channel parameters.}\vspace{-5pt}
\label{tab:dimensions}
\scriptsize
\renewcommand{\arraystretch}{1.1}

\resizebox{\columnwidth}{!}{%
\begin{tabular}{|c|c|c|}
\hline
Parameter & Dimension & Description \\
\hline

$\mtr{H}{D}$ & $N \times M$ & Propagation chan. between CEs and readers \\
\hline

$\bhc$ & $M \times 1$ & Propagation chan. between CEs and BD \\
\hline

$\bhr$ & $N \times 1$ & Propagation chan. between BD and readers \\
\hline

$\mtr{T}{C}$ & $M \times M$ & CEs transmitter RF-chain gain \\
\hline

$\mtr{R}{C}$ & $M \times M$ & CEs receiver RF-chain gain \\
\hline

$\mtr{T}{R}$ & $N \times N$ & Readers transmitter RF-chain gain \\
\hline

$\mtr{R}{R}$ & $N \times N$ & Readers receiver RF-chain gain \\
\hline

\end{tabular}%
}
\end{table}

The transmitted signal from \glspl{ce} is
$
\mtr{R}{C} \mtr{T}{C}^{-1} \bx,
$
where $\mtr{R}{C} \mtr{T}{C}^{-1}$ is for the reciprocity calibration, and $\bx \in \complexset{M}{1}$ is the beamforming vector.  
The received signal in the readers is 
\begin{align} 
    \by &\!=\! \mtr{T}{R} \mtr{R}{R}^{-1} \mtr{H}{C,R} \mtr{R}{C} \mtr{T}{C}^{-1} \bx \!+\! \gamma \mtr{T}{R} \mtr{R}{R}^{-1} \bh_\text{B,R} \mtr{h}{C,B}^\trp \mtr{R}{C} \mtr{T}{C}^{-1} \bx \!+\! \bw \nonumber \\
    &=\! \mtr{T}{R} \mtr{H}{D} \mtr{R}{C} \bx + \gamma \mtr{T}{R} \bhr  \bhc^\trp \mtr{R}{C} \bx + \bw,
\end{align}
where $\mtr{T}{R} \mtr{R}{R}^{-1}$ represents the reciprocity calibration applied in the reader, $\gamma$ is the reflection coefficient of the \gls{bde}, and $\bw \in \complexset{N}{1}$ is Gaussian noise with covariance matrix $\mtr{Q}{w}$.

\section{Estimation of Calibration Coefficients} \label{sec:est_calb_coef}
We study two reciprocity calibration schemes: global calibration, where all $L$ APs participate in calibration, and local calibration, where only the active $M+N$ APs are calibrated.
The choice of scheme affects the calibration-error covariance of the active APs and, consequently, the BackCom performance. We compare these schemes to determine whether calibrating the full network provides benefits over calibrating only the active APs.

To enable coherent cooperation among distributed APs, an over-the-air reciprocity calibration procedure is considered. Using the terminology and notation of \cite{larsson2024massive}, let $\varphi_l = t_{l} + r_{l}$ denote the unknown phase parameter of AP $l$, for $l=1,\ldots, L$, where $t_l$ and $r_l$ denote the phase values associated with the transmit and receive chains, respectively. By exchanging calibration pilots, AP pairs obtain noisy observations of their relative phase differences. A generic pairwise measurement between AP $i$ and AP $j$ is modeled as
\begin{align}
y_{ij} = \varphi_i - \varphi_j + w_{ij},
\end{align}
where $w_{ij}$ denotes the corresponding measurement noise. All phase values are defined modulo $2\pi$, and it is assumed that $\abs{\varphi_i - \varphi_j}$ is sufficiently small such that the modulo-$2\pi$ operation can be neglected. 
This corresponds to a scenario where only small residual phase offsets among the APs need to be corrected.

\subsection{Global Calibration}\label{sec:global}
In global calibration, all $L$ APs participate in the calibration procedure. Collecting all available pairwise measurements yields the linear observation model \cite{larsson2024massive}
\begin{align}
\mathbf{y}_\text{cal} = \bD \mtr{\varphi}{glo} + \mathbf{w}_\text{cal},
\end{align}
where $\mathbf{y}_\text{cal} \in \realset{K}{1}$ denotes the stacked measurement vector, and $K$ is the total number of available measurements. The vector $\mtr{\varphi}{glo} = [\varphi_1,\ldots,\varphi_{L}]^\trp$ contains the AP phase parameters, while $\mathbf{w}_\text{cal}$ represents the zero-mean measurement noise with the covariance matrix $\bQ_\text{cal} \in \realset{K}{K}$. The matrix $\bD \in \mathbb{R}^{K \times L}$ is the incidence matrix determined by the network topology and the available pairwise AP measurements. In particular, each row of $\bD$ corresponds to one pairwise measurement, whose $i$th and $j$th entries are $1$ and $-1$, respectively, while all other entries are zero. 

The phase measurements can be represented by a graph $\mathcal{G}$, where antennas correspond to nodes and pairwise measurements between antennas correspond to edges as shown in Fig.~\ref{fig:global_vs_local}. 
The calibration graph $\mathcal G$ is assumed connected, which requires $K\ge L-1$.

For example, in the complete graph topology, all AP pairs participate in calibration, providing the highest measurement redundancy at the expense of increased signaling overhead. In a linear graph topology, only adjacent APs exchange pilots, resulting in lower complexity and reduced calibration overhead.

The weighted Laplacian matrix associated with $\mathcal{G}$ is given by
$
   \bL = \bD^\trp \bQ_\text{cal}^{-1} \bD, 
$
where the weighting is determined by the noise covariance matrix $\bQ_\text{cal}$.
Its decomposition can be expressed as~\cite{larsson2024massive}
\begin{equation} \label{eq:laplacian}
\bL = \bZ \boldsymbol{\Lambda} \bZ^\trp,
\end{equation}
where the columns of $\bZ \in \realset{L}{(L-1)}$ are the orthonormal eigenvectors of $\bL$ spanning the subspace orthogonal to $\mathbf{1}$, and the diagonal matrix $\boldsymbol{\Lambda} \in \realset{(L-1)}{(L-1)}$ contains the nonzero eigenvalues of $\bL$. Here, $\mathbf{1}$ denotes an all-ones vector of appropriate dimension.

The unknown phase offsets are estimated using  least-squares: 
$
{\mtr{\hat \varphi}{glo}}
= \arg\min_{\mtr{\varphi}{glo}} \left\| \mathbf{y}_\text{cal} - \bD \mtr{\varphi}{glo} \right\|^2.
$
Since only pairwise phase differences are observed, $\mtr{\varphi}{glo}$ is identifiable only up to an arbitrary common phase offset, i.e., up to an additive term $\lambda \mathbf{1}$. Setting $\lambda$ to zero does not affect the beamforming performance because the CEs and readers are jointly calibrated.
Hence, the resulting unique least-squares solution is given by \cite{larsson2024massive}
$
    \mtr{\hat \varphi}{glo} = \bZ(\bZ^\trp \bD^\trp \bQ_\text{cal}^{-1} \bD \bZ)^{-1} \bZ^\trp \bD^\trp \bQ_\text{cal}^{-1} \by_\text{cal}.
$
The mean and covariance of $ \mtr{\hat \varphi}{glo}$ are $\ex{ \mtr{\hat \varphi}{glo}} = \bZ \bZ^\trp \mtr{\varphi}{glo}$ and $\cov{ \mtr{\hat{\varphi}}{glo}} = \bZ \boldsymbol{\Lambda}^{-1} \bZ^\trp$ \cite{larsson2024massive}.
The estimated phases are used for reciprocity calibration as explained in Section~\ref{sec:reciprocity_calb}.

For analysis purposes in the next section, we define the average phase value as
$
\bar{\varphi}_{\text{glo}} = \frac{1}{L}\mathbf{1}^\top  \mtr{\varphi}{glo}.
$

\subsection{Local Calibration}
In local calibration, only the $M+N$ APs participating in BackCom exchange calibration pilots, while the remaining APs are excluded from the calibration process. For example, in Fig.~\ref{fig:global_vs_local}, only the APs located on the left side of the local calibration line exchange calibration pilots. The remaining APs on the right side neither exchange calibration pilots nor participate in the calibration procedure. 

In this case, the calibration model is formed only for the participating APs. The corresponding incidence matrix $\mtr{D}{loc}$ is constructed using the available pairwise measurements among these APs. The derivations in Section \ref{sec:global} are directly applicable with the reduced-dimension matrix $\mtr{D}{loc} \in \realset{K_\text{loc}}{(M+N)}$ and vector $\mtr{\varphi}{loc} \in \realset{(M+N)}{1}$. 
The local calibration graph is also assumed connected, requiring $K_{\mathrm{loc}}\ge M+N-1$.
Consequently, the corresponding weighted Laplacian matrix in \eqref{eq:laplacian}, least-squares estimate, and estimation covariance are obtained using similar calculations as in the 
global calibration case. 

Similarly, for the analysis in the next section, we define the average phase for local calibration as
$
\bar{\varphi}_{\text{loc}} = \frac{1}{M+N}\mathbf{1}^\top \mtr{\varphi}{loc}.
$

Note that, in the remainder of the paper, we only consider the $M+N$ APs participating in BackCom. The remaining APs are used only during the calibration stage and are not included in the subsequent derivations or signal models.

\section{Analysis of Reciprocity Calibration Error}
\label{sec:OTA_error}
To isolate the impact of calibration errors, we assume that $\mtr{H}{R,C}$ and $\mtr{h}{B,C} \mtr{h}{R,B}^\trp$ are perfectly known. In practice, channel estimation errors would introduce additional beamforming mismatch, making the \gls{sinr} dependent on both error sources.

In the case of a calibration error, the received signal is
\begin{equation} 
    \by = \mtr{E}{R} \mtr{T}{R} \mtr{H}{D} \mtr{R}{C} \mtr{E}{C} \bx + \gamma \mtr{E}{R} \mtr{T}{R} \bhr \bhc^\trp \mtr{R}{C} \mtr{E}{C} \bx + \bw,
\end{equation}
where diagonal matrices $\mtr{E}{C}$ and $\mtr{E}{R}$ denote the calibration errors in the CEs and readers due to the estimated calibration coefficients (obtained as in Section~\ref{sec:est_calb_coef}), and are defined as
\begin{align}
\mtr{E}{C}
&=
\operatorname{diag}\!\left(
e^{j(\hat{\phi}_1-\phi_1)},
\ldots,
e^{j(\hat{\phi}_M-\phi_M)}
\right)
\in \mathbb{C}^{M \times M}, \\
\mtr{E}{R}
&=
\operatorname{diag}\!\left(
e^{-j(\hat{\psi}_1-\psi_1)},
\ldots,
e^{-j(\hat{\psi}_N-\psi_N)}
\right)
\in \mathbb{C}^{N \times N},
\end{align}
where $\phi_m = t_{\text{C},m} + r_{\text{C},m}$, $\psi_n = t_{\text{R},n} + r_{\text{R},n}$, and $\hat{\phi}_m$ and $\hat{\psi}_n$ are the estimates of $\phi_m$ and $\psi_n$.

The received signal in the $n$th reader can be written as 
\begin{align} \label{eq:rx_signal}
y_n
&=
e^{-j(\hat{\psi}_n-\psi_n)} e^{-jt_{\text{R},n}}
\Bigg(
\sum_{m\in\mathcal{C}}
h^{\text{D}}_{n,m}
e^{jr_{\text{C},m}}
e^{j(\hat{\phi}_m-\phi_m)}
x_m \nonumber \\
&\quad +
\gamma h_{\text{R},n}
\sum_{m\in\mathcal{C}}
h_{\text{C},m}
e^{jr_{\text{C},m}}
e^{j(\hat{\phi}_m-\phi_m)}
x_m
\Bigg) + w_n,
\end{align}
where 
$h^{\mathrm{D}}_{n,m} \in \mathbb{C}$ is the $(n,m)$th element of the direct channel matrix $\mtr{H}{D}$, $h_{\text{R},n} \in \mathbb{C}$ is the $n$th element of the vector $\bhr$,
$h_{\text{C},m} \in \mathbb{C}$ is the $m$th element of the vector $\bhc$, and $x_m \in \mathbb{C}$ is the $m$th element of $\bx$.

For analysis purposes, we define the vectors 
\begin{equation}
\boldsymbol{\varphi} =
\begin{bmatrix}
\boldsymbol{\phi} \\
\boldsymbol{\psi}
\end{bmatrix} \in \realset{(M+N)}{1},
\qquad
\hat{\boldsymbol{\varphi}} =
\begin{bmatrix}
\hat{\boldsymbol{\phi}} \\
\hat{\boldsymbol{\psi}}
\end{bmatrix},
\qquad
\tilde{\boldsymbol{\varphi}} =
\begin{bmatrix}
\tilde{\boldsymbol{\phi}} \\
\tilde{\boldsymbol{\psi}}
\end{bmatrix},
\end{equation}
where $\boldsymbol{\phi}=[\phi_1,\ldots,\phi_M]^\top$ and 
$\boldsymbol{\psi}=[\psi_1,\ldots,\psi_N]^\top$ denote the true calibration coefficients of the CEs and readers, respectively, and $\hat{\boldsymbol{\varphi}}$ contains their estimates. 
Then, the zero-mean phase error vector is defined as \cite{larsson2024massive}
\begin{equation}\label{eq:modified_phase_error}
\tilde{\boldsymbol{\varphi}} = \hat{\boldsymbol{\varphi}} - \boldsymbol{\varphi} + \bar \varphi \mathbf{1},
\end{equation}
where $\tilde{\boldsymbol{\varphi}}$ has zero-mean, and $\bar{\varphi}$ denotes the average phase value, i.e., $\bar{\varphi}=\bar{\varphi}_{\text{glo}}$ for global calibration and $\bar{\varphi}=\bar{\varphi}_{\text{loc}}$ for local calibration. Here, $\boldsymbol{\varphi}$ contains only the phase parameters of the $M+N$ APs participating in BackCom, regardless of the calibration type, since only these APs are relevant to the performance analysis.

The received signal in \eqref{eq:rx_signal} can be rewritten using \eqref{eq:modified_phase_error}, following a similar approach to
\cite{larsson2024massive} for general distributed MIMO systems, as follows:
\begin{align}
y_n
&=
e^{-j(\tilde{\psi}_n-\bar \varphi)} e^{-jt_{\text{R},n}}
\Bigg(
\sum\nolimits_{m\in\mathcal{C}}
h^{\text{D}}_{n,m} e^{jr_{\text{C},m}}
e^{j(\tilde{\phi}_m-\bar \varphi)} x_m
\nonumber \\ 
& \quad +
\gamma h_{\text{R},n}
\sum\nolimits_{m\in\mathcal{C}}
h_{\text{C},m} e^{jr_{\text{C},m}}
e^{j(\tilde{\phi}_m-\bar \varphi)} x_m
\Bigg) + w_n
\nonumber \\
&=
e^{-jt_{\text{R},n}}
\Bigg(
\sum\nolimits_{m\in\mathcal{C}}
h^{\text{D}}_{n,m} e^{jr_{\text{C},m}}
e^{j(\tilde{\phi}_m-\tilde{\psi}_n)} x_m
\nonumber \\
&\quad
+
\gamma h_{\text{R},n}
\sum\nolimits_{m\in\mathcal{C}}
h_{\text{C},m} e^{jr_{\text{C},m}}
e^{j(\tilde{\phi}_m-\tilde{\psi}_n)} x_m
\Bigg) + w_n
\nonumber \\
&\approx
e^{-jt_{\text{R},n}}
\Bigg(
\sum\nolimits_{m\in\mathcal{C}}
h^{\text{D}}_{n,m} e^{jr_{\text{C},m}}
(1 + j(\tilde{\phi}_m-\tilde{\psi}_n)) x_m
\nonumber \\ 
& +
\gamma h_{\text{R},n}
\sum\nolimits_{m\in\mathcal{C}}
h_{\text{C},m} e^{jr_{\text{C},m}}
(1 + j(\tilde{\phi}_m-\tilde{\psi}_n)) x_m
\Bigg) + w_n,
\end{align}
where we used $e^x \approx 1 + x$, valid for sufficiently small $x$.
The received signal in all the readers is written as 
\begin{equation}
\begin{aligned}
\by
&\approx
\mtr{T}{R}
\Big[
\gamma \bhr \bhc^\top \mtr{R}{C} \bx +  \mtr{H}{D} \mtr{R}{C} \bx\\
&\quad
+
j\big(\mtr{H}{D}+\gamma \bhr \bhc^\top\big)
\mtr{R}{C} \diag{\boldsymbol{\tilde{\phi}}}\bx \\
&\quad
-
j \diag{\boldsymbol{\tilde{\psi}}} 
\big(\mtr{H}{D}+\gamma \bhr \bhc^\top\big)
\mtr{R}{C} \bx
\Big]  + \bw, \\
&=
\mtr{T}{R}
\Big[
\gamma \bhr \bhc^\top \mtr{R}{C} \bx +  \mtr{H}{D} \mtr{R}{C} \bx
\\
&\quad
+\, j \big(\mtr{H}{D}+\gamma \bhr \bhc^\top\big)
\mtr{R}{C} \diag{\bx}\,
\tilde{\boldsymbol{\phi}}
\\
&\quad
-\, j
\diag{
\big(\mtr{H}{D}+\gamma \bhr \bhc^\top\big) \mtr{R}{C} \bx
}
\tilde{\boldsymbol{\psi}}
\Big]  + \bw.
\end{aligned}
\end{equation}
The received signal can further be re-expressed as 
\begin{equation} \label{eq:final_rx}
\begin{aligned}
&\by
\approx
\gamma \mtr{T}{R} \bhr \bhc^\top \mtr{R}{C} \bx
+
\bA \tilde{\boldsymbol{\varphi}} + \mtr{T}{R}\mtr{H}{D}\mtr{R}{C} \bx + \bw,
\\[4pt]
&\mathbb{E}[\tilde{\boldsymbol{\varphi}}]=\mathbf{0}, \quad
\mathbb{E}[\tilde{\boldsymbol{\varphi}}\tilde{\boldsymbol{\varphi}}^\herm]=\bQ,
\\[6pt]
&\bA
=
j \begin{bmatrix}
\left(\mtr{T}{R}
\big(\mtr{H}{D}+\gamma \bhr \bhc^\top\big)
\mtr{R}{C}
\diag{\bx}\right)^\trp
\\
- \left(\mtr{T}{R}
\diag{
\big(\mtr{H}{D}+\gamma \bhr \bhc^\top\big)
\mtr{R}{C} \bx} \right)^\trp
\end{bmatrix}^\trp,
\end{aligned}
\end{equation}
where $\bA\!\in\!\complexset{N}{(M+N)}$ and $\bQ =\cov{\hat{\boldsymbol{\varphi}}}\!\in\!\realset{(M+N)}{(M+N)}$ is calculated as in Section \ref{sec:est_calb_coef} and assumed known.~\footnote{The rows and columns of $\bQ$ must be consistent with the ordering used in $\tilde{\boldsymbol{\varphi}}$ in~\eqref{eq:final_rx}. 
For global calibration, the submatrix of the full estimation
covariance matrix corresponding to the selected $M+N$ APs
is extracted.}

We introduce a linear receive beamforming vector 
$\mathbf{u} \in \complexset{N}{1}$, and the received signal becomes
\begin{equation} \label{eq:modified_rx_signal}
\mathbf{u}^\herm \by
\!\approx\!
\underbrace{\gamma \mathbf{u}^\herm \mtr{T}{R} \bhr \bhc^\top \mtr{R}{C} \bx}_{\text{desired signal}}
\!+\!
\underbrace{\mathbf{u}^\herm \mathbf{A} \tilde{\boldsymbol{\varphi}}}_{\text{calib. error}}
\!+\!
\underbrace{\mathbf{u}^\herm\mtr{T}{R}\mtr{H}{D}\mtr{R}{C} \bx}_{\text{direct-link interference}}
\!+\!
\underbrace{\mathbf{u}^\herm \mathbf{w}}_{\text{noise}}.
\end{equation}
The average power of the calibration error term $\bu^\herm \mathbf{A}\tilde{\boldsymbol{\varphi}}$ can be expressed as
$
\mathbb{E}\!\left[ \left| \mathbf{u}^\herm \mathbf{A} \tilde{\boldsymbol{\varphi}} \right|^2 \right]
= \mathbf{u}^\herm \, \mathbb{E}\!\left[ \mathbf{A} \mathbf{Q} \mathbf{A}^\herm \right] \mathbf{u},
$
where the expectation is over the phase error and reflection coefficient.
The matrix $\mathbf{A}$ can be decomposed as $
\mathbf{A} = \mtr{A}{D} + \gamma \mtr{A}{BD}$,
where
\begin{align} \label{eq:AD_and_ABD}
    \mtr{A}{D}
&=
\begin{bmatrix}
j\mtr{T}{R}
\mtr{H}{D}
\mtr{R}{C}
\diag{\bx}
&
-j\mtr{T}{R}\diag{\mtr{H}{D}\mtr{R}{C} \bx}
\end{bmatrix} \nonumber \\
    \mtr{A}{BD}
&=
\begin{bmatrix}
j\mtr{T}{R}
\bhr \bhc^\top
\mtr{R}{C}
\diag{\bx}
&
- j\mtr{T}{R}
\diag{
\bhr \bhc^\top
\mtr{R}{C} \bx}
\end{bmatrix}.
\end{align}
Then,
\begin{equation}
\begin{aligned}
\mathbb{E}\!\left[ \mathbf{A} \mathbf{Q} \mathbf{A}^\herm \right]
&= \mtr{A}{D} \mathbf{Q} \mtr{A}{D}^\herm
+ \mathbb{E}[\gamma] \mtr{A}{BD} \mathbf{Q} \mtr{A}{D}^\herm \\
&\quad
+ \mathbb{E}[\gamma^*] \mtr{A}{D} \mathbf{Q} \mtr{A}{BD}^\herm
+ \mathbb{E}[|\gamma|^2] \mtr{A}{BD} \mathbf{Q} \mtr{A}{BD}^\herm.
\end{aligned}
\end{equation}
Assuming $\mathbb{E}[\gamma] = 0$ and $\mathbb{E}[|\gamma|^2] = \sigma_\gamma^2$, $\mathbb{E}\!\left[ \left| \mathbf{u}^\herm \mathbf{A} \tilde{\boldsymbol{\varphi}} \right|^2 \right]$ is then given as 
$
\mathbb{E}\!\left[ \left| \mathbf{u}^\herm \mathbf{A} \tilde{\boldsymbol{\varphi}} \right|^2 \right]
=
\mathbf{u}^\herm
\Big(
\mtr{A}{D} \mathbf{Q} \mtr{A}{D}^\herm
+
\sigma_\gamma^2 \mtr{A}{BD} \mathbf{Q} \mtr{A}{BD}^\herm
\Big)
\mathbf{u}.
$

Finally, the resulting \gls{sinr} for the signal in~\eqref{eq:modified_rx_signal} is
\begin{equation}\label{eq:sinr_reciprocity_avg}
\begin{aligned}
&\mathrm{SINR} = \\
&\frac{
\sigma_\gamma^2 \left| \mathbf{u}^\herm \mtr{T}{R} \bhr \bhc^\top \mtr{R}{C} \bx \right|^2
}{
\mathbf{u}^\herm
\Big(
\mtr{A}{D} \mathbf{Q} \mtr{A}{D}^\herm
+
\sigma_\gamma^2 \mtr{A}{BD} \mathbf{Q} \mtr{A}{BD}^\herm
+
\mtr{Q}{w}
\Big)
\mathbf{u}
+
\left| \mathbf{u}^\herm \mtr{T}{R} \mtr{H}{D} \mtr{R}{C} \bx \right|^2
}.
\end{aligned}
\end{equation}
In \eqref{eq:sinr_reciprocity_avg}, the numerator represents the desired backscatter signal power. The term $\left| \mathbf{u}^\herm \mtr{T}{R} \mtr{H}{D} \mtr{R}{C} \bx \right|^2$ denotes the direct-link interference at the readers. The term $\mathbf{u}^\herm \mtr{A}{D} \mathbf{Q} \mtr{A}{D}^\herm \mathbf{u}$ represents the additional direct-link interference caused by calibration errors, while $\sigma_\gamma^2 \mathbf{u}^\herm \mtr{A}{BD} \mathbf{Q} \mtr{A}{BD}^\herm \mathbf{u}$ represents the loss of coherent gain on the backscatter link due to calibration errors. The term $\mathbf{u}^\herm \mtr{Q}{w} \mathbf{u}$ is the noise power after receive combining.

\input{closed_form_BF}

\section{Numerical Results}
In this section, we provide numerical results to evaluate the impact of calibration errors on the performance of the backscatter communication in the distributed antenna system. 

\begin{figure}[tbp]
  \centering
  \includegraphics[width=0.88\columnwidth]{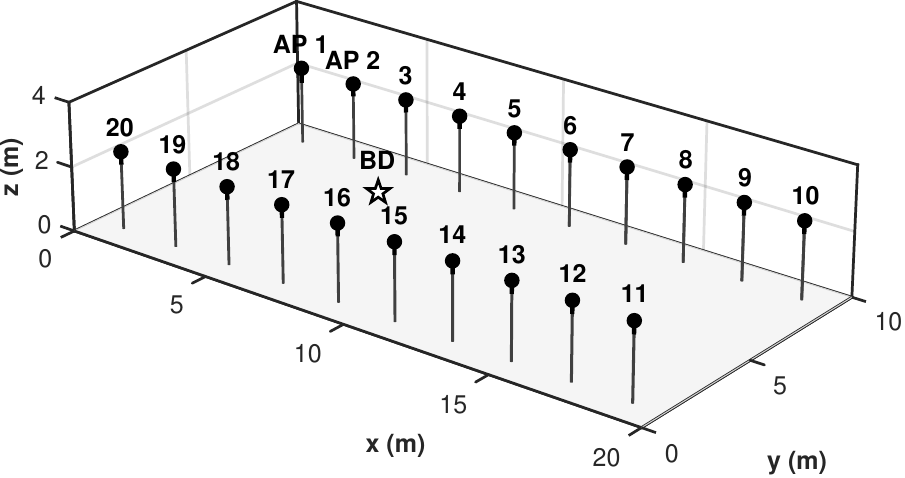}
  \caption{Simulation setup with AP deployment.\vspace{-7pt}}
  \label{fig:sim_mod}
\end{figure}

We consider $20$ single-antenna APs and one BD, as shown in Fig.~\ref{fig:sim_mod}, which also illustrates the AP locations.~\footnote{The APs represent an emerging distributed MIMO infrastructure that supports conventional communication services and is also reused for BackCom.}
The room is $20\times10\times4$ \gls{m} with six reflectors: four side walls, ground, and ceiling. 
The propagation channels are generated using a spherical wave propagation model. Specifically, each channel coefficient between two antennas is modeled as
\begin{align}
h = \frac{\lambda}{4\pi d_0} e^{-j \frac{2\pi}{\lambda} d_0}
+ \sum\nolimits_{s=1}^{S} \frac{g \lambda}{4\pi d_s} e^{-j \frac{2\pi}{\lambda} d_s},
\end{align}
where $\lambda=0.125$ \gls{m} is the carrier wavelength, $d_0$ denotes the direct line-of-sight propagation distance, $d_s$ is the propagation distance of the $s$-th reflected path, $S=6$ is the number of considered first-order reflections, and $g=0.5$ is the reflection coefficient of the surrounding surfaces.

For the calibration measurements, we consider complete and linear topologies, whose weighted Laplacians are given in \cite{larsson2024massive}.
The calibration noise covariance is modeled as $\bQ_\text{cal} = \sigma_\text{cal}^2 \eye$.
The \gls{snr} during the calibration step is $\snrCal = 1/{\sigma^2_\text{cal}}$. The calibration noise corresponds to a phase error with standard deviation $\sigma_\text{cal}$ radians, i.e., $\sigma_\text{cal} \cdot 180/\pi$ degrees. For example, a calibration SNR of 20 dB corresponds to a phase error with $5.7$ degrees standard deviation.

After the calibration step, for the BackCom phase, the noise covariance matrix is selected as $\mtr{Q}{w} = 10^{-11} \eye$. The remaining parameters are $\sigma_\gamma^2 = 1$ and $P=1$.

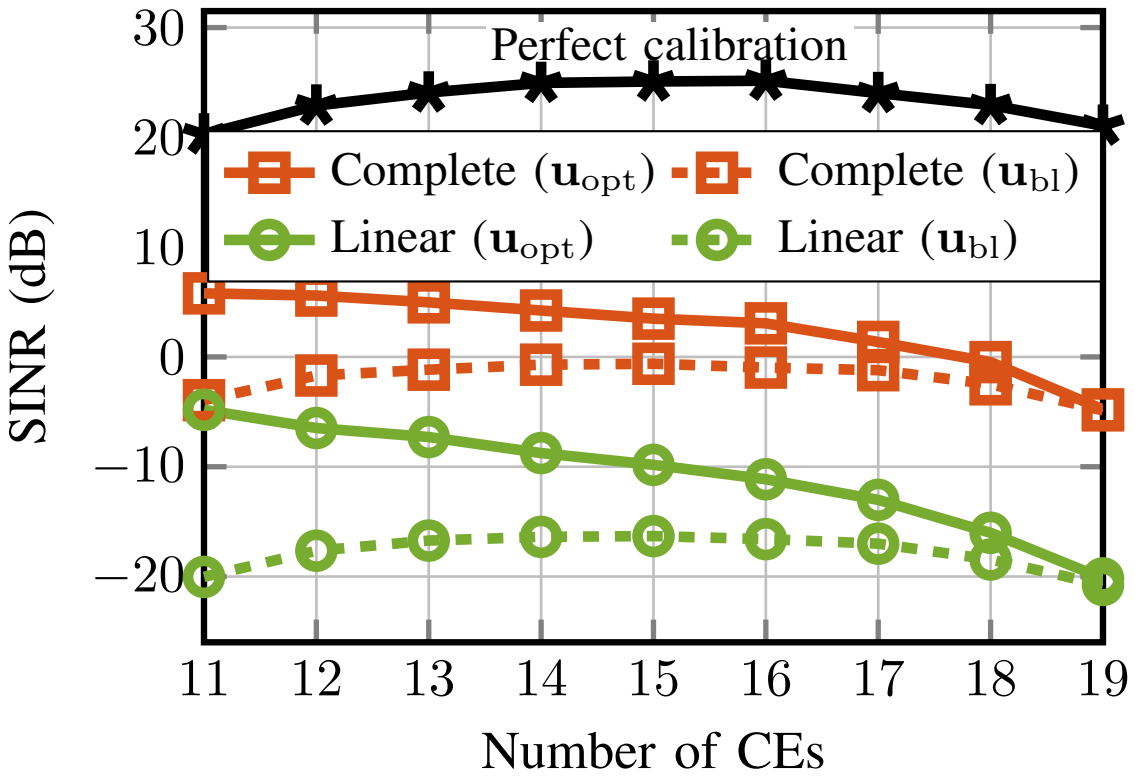
\begin{figure}[tbp]
  \centering
  \input{figures/figure_CE_vs_SINR_v2/figure_CE_vs_SINR.tex}
  \caption{The effect of AP partitioning under calibration error.\vspace{-7pt}}
  \label{fig:sinr_vs_numCE_sync_error}
\end{figure}

In Fig.~\ref{fig:sinr_vs_numCE_sync_error}, we investigate the effect of AP partitioning under calibration errors for linear and complete topologies. All APs participate in BackCom ($L=M+N$). In this case, local and global calibration are equivalent.  For each number of CEs, the remaining APs act as readers. 
Results are obtained via Monte-Carlo simulations with random \gls{bde} locations and random AP role assignments at $\snrCal = 20$ dB.

We consider two receive beamforming schemes: an optimal combiner given in \eqref{eq:opt_rx_bf}, which accounts for the calibration error covariance matrix, and a baseline combiner $\bu_{\text{bl}}$, designed by neglecting the calibration error (i.e., $\bQ = 0$).

For the considered system model and beamforming design, without calibration error, increasing the number of CEs initially improves the SINR due to enhanced beamforming gain. However, beyond a certain point, the SINR decreases as fewer APs remain available for receive combining.

Under calibration error, the complete topology outperforms the linear topology, since it offers more calibration measurements.
Moreover, the optimal combiner partially mitigates the impact of calibration errors by exploiting their covariance structure.
As a result, having more readers is beneficial, 
since calibration-error mitigation is primarily handled at the receiver, while the transmit precoder focuses on direct-link interference suppression.
In addition, when there is only a single reader, the performance is independent of the receive combiner, since scaling the received signal does not change the SINR.

Overall, the optimal AP partitioning depends on the calibration error level, the beamforming strategy, and the AP deployment, highlighting the need for partitioning algorithms tailored to specific scenarios.

\begin{figure}[tbp]
  \centering
\input{figures/figure_calbSNR_vs_SINR/figure_calbSNR_vs_SINR}\vspace{-5pt}
  \caption{SINR versus calibration SNR (with corresponding standard dev. $\sigma_\text{cal}$ in degrees) for different calibration types.}
  \label{fig:calbSNR_vs_SINR}
\end{figure}
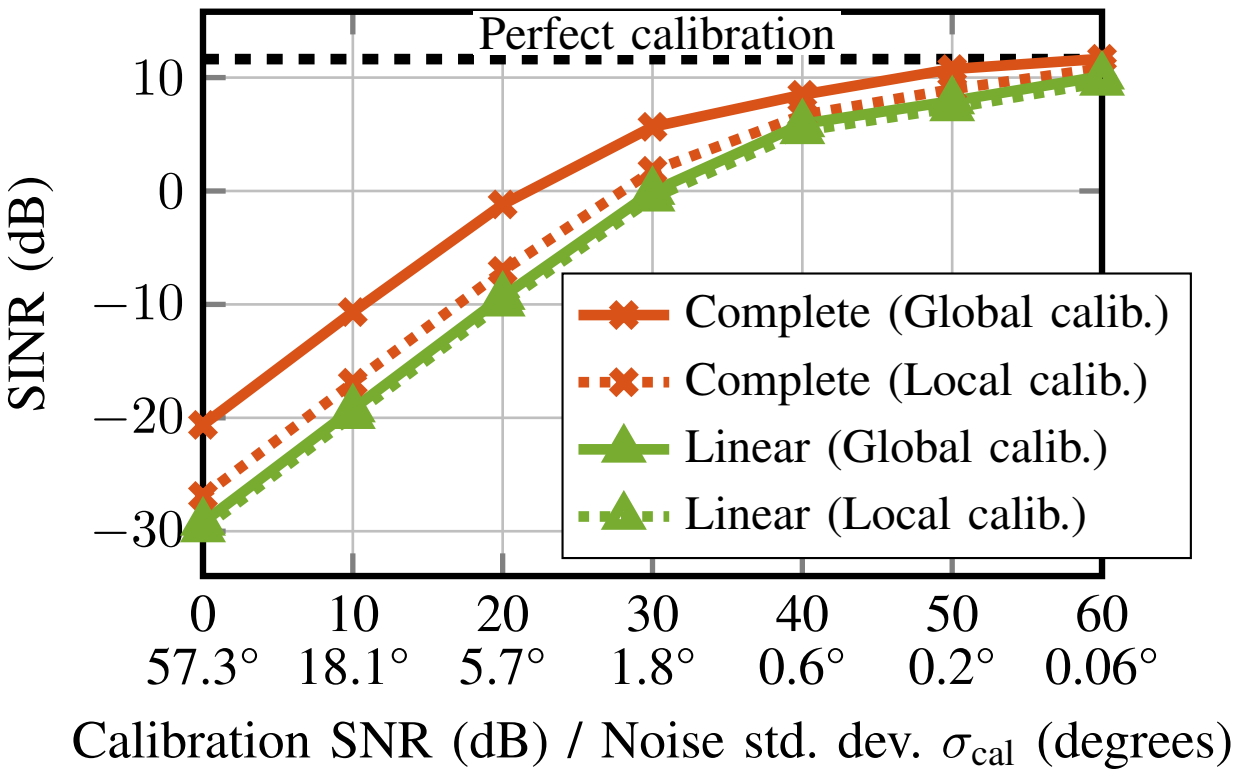

In Fig.~\ref{fig:calbSNR_vs_SINR}, the effect of calibration SNR and calibration type on the achieved SINR is shown for different topologies. Results are obtained via Monte-Carlo simulations with random \gls{bde} locations.
APs $4,5,$ and $6$ are CEs, and APs $7$ and $8$ are readers. 
Global calibration involves all $20$ APs during the calibration step, while local calibration uses only APs $4$–$8$, resulting in different covariance matrices $\mathbb{E}[\tilde{\boldsymbol{\varphi}}\tilde{\boldsymbol{\varphi}}^\herm]=\bQ$.

For the complete topology, global calibration outperforms local calibration, whereas for the linear topology the performance difference is negligible.
The SINR improves with increasing calibration SNR and approaches the perfect calibration benchmark at high $\snrCal$. The performance loss compared to perfect calibration is mainly dominated by $\mathbf{u}^\herm \mtr{A}{D} \mathbf{Q} \mtr{A}{D}^\herm \mathbf{u}$, which represents additional direct-link interference caused by calibration errors. This shows that interference suppression is highly sensitive to small phase errors.

Overall, global calibration with complete topology provides the best performance, while local calibration with linear topology is attractive for resource-constrained scenarios.

\section{Conclusion}

This paper studies the impact of joint reciprocity calibration errors on backscatter communication in distributed antenna systems under different calibration topologies and AP partitioning strategies. A calibration-aware beamforming framework was proposed, where the transmit precoder suppresses direct-link interference, and the receive combiner reduces the impact of calibration errors. The results show that the proposed receive combiner outperforms the baseline design.
Furthermore, global calibration with a complete graph topology achieves the best performance, while local calibration remains attractive for resource-limited scenarios.

Overall, the findings highlight the importance of accounting for calibration errors in AP partitioning and beamforming design. Future work may include robust design methods under calibration uncertainty.  
\vspace{-2pt}

\linespread{0.95}\selectfont
\bibliographystyle{IEEEtran}
\vspace{-4pt}
\bibliography{references}
\end{document}

%% file: glossaries.tex
\usepackage{xspace} 
\usepackage[acronym,nogroupskip,nonumberlist,nopostdot]{glossaries}
\usepackage{xparse}

\newcommand{\vectr}[1]{\boldsymbol{\mathrm{#1}}}
\newcommand{\matr}[1]{\boldsymbol{\mathrm{#1}}}

\newcommand\norm[1]{\left\lVert#1\right\rVert}
\newcommand\abs[1]{\left\lvert#1\right\rvert}

\newcommand{\eye}{\matr{I}}

\newcommand{\RomanNumeralCaps}[1]{\MakeUppercase{\romannumeral #1}}

\newcommand{\bH}{\matr{H}}

\newcommand{\bhc}{\matr{h}_\text{C}}

\newcommand{\bhr}{\matr{h}_\text{R}}
\newcommand{\bQ}{\matr{Q}}
\newcommand{\bL}{\matr{L}}

\newcommand{\bA}{\matr{A}}

\newcommand{\bw}{\vectr{w}}

\newcommand{\bb}{\vectr{b}}
\newcommand{\bh}{\vectr{h}}
\newcommand{\bu}{\vectr{u}}

\newcommand{\bV}{\matr{V}}
\newcommand{\bZ}{\matr{Z}}

\newcommand{\bD}{\matr{D}}

\newcommand{\bx}{\vectr{x}}
\newcommand{\bz}{\vectr{z}}

\newcommand{\by}{\vectr{y}}

\NewDocumentCommand{\mtr}{m m o}{%
  \IfNoValueTF{#3}
    {\matr{#1}_{\text{#2}}}
    {\matr{#1}_{\text{#2}}^{\text{#3}}}
}

\newcommand{\Pbf}{\mathcal{P}_{\text{BF}}}

\newcommand{\herm}{\mathsf{H}}

\newcommand{\trp}{\mathsf{T}}

\newcommand{\snrCal}{\text{SNR}_{\text{cal}}}

\newcommand{\realset}[2]{ \mathbb{R}^{#1 \times #2}  }
\newcommand{\complexset}[2]{ \mathbb{C}^{#1 \times #2}  }

\newcommand{\ex}[1]{ \operatorname{E}\left\{#1\right\} }

\newcommand{\cov}[1]{ \operatorname{Cov}\left\{#1\right\} }

\newcommand{\diag}[1]{\operatorname{diag} \left( #1 \right) }

\newacronym{2d}{2D}{two-dimensional}
\newacronym{3d}{3D}{three-dimensional}
\newacronym{4g}{4G}{fourth generation}
\newacronym{5g}{5G}{fifth generation}
\newacronym{5gnr}{5G NR}{5G New Radio}
\newacronym{3gpp}{3GPP}{third-generation partnership project}
\newacronym{adc}{ADC}{analog-to-digital converter}
\newacronym{am}{AM}{amplitude modulation}
\newacronym{ambc}{AmBC}{ambient BC}
\newacronym{ap}{AP}{access point}
\newacronym{ar}{AR}{augmented reality}
\newacronym{aoa}{AOA}{angle-of-arrival}
\newacronym{ao}{AO}{alternating optimization}
\newacronym{agc}{AGC}{automatic gain control}
\newacronym{awgn}{AWGN}{additive white Gaussian noise}
\newacronym{bc}{BackCom}{backscatter communication}
\newacronym{bde}{BD}{backscatter device}
\newacronym{bf}{BF}{beamforming}
\newacronym{ber}{BER}{bit error rate}
\newacronym{bs}{BS}{base station}
\newacronym{bibc}{BiBC}{bistatic backscatter communication}
\newacronym{ce}{CE}{carrier emitter}
\newacronym{csi}{CSI}{channel state information}
\newacronym{cpu}{CPU}{central processing unit}
\newacronym{cvx}{CVX}{convex optimization toolbox}
\newacronym{crb}{CRB}{Cram\'er-Rao bound}
\newacronym{dac}{DAC}{digital-to-analog converter}
\newacronym{dmimo_s}{D-MIMO}{distributed MIMO}
\newacronym{dl}{DL}{downlink}
\newacronym{dmimo}{D-MIMO}{distributed multiple-input multiple-output}
\newacronym{doa}{DOA}{direction-of-arrival}
\newacronym{dli}{DLI}{direct link interference}
\newacronym{dft}{DFT}{discrete Fourier transform}
\newacronym{dtft}{DTFT}{discrete-time Fourier transform}
\newacronym{dp}{DP}{dynamic programming}
\newacronym{en}{EN}{energy neutral}
\newacronym{end}{END}{energy neutral device}
\newacronym{eirp}{EIRP}{effective isotropic radiated power}
\newacronym{etsi}{ETSI}{European Telecommunications Standards Institute}
\newacronym{evd}{EVD}{eigenvalue decomposition}
\newacronym{fdd}{FDD}{frequency-division duplexing}
\newacronym{fdma}{FDMA}{frequency-division multiple access}
\newacronym{fft}{FFT}{fast Fourier transform}
\newacronym{gs}{GS}{grid search}
\newacronym{gd}{GD}{gradient descent}
\newacronym{gsm}{GSM}{Global System for Mobile Communications}  
\newacronym{gna}{GNA}{Girvan-Newman algorithm}
\newacronym{glrt}{GLRT}{generalized log-likelihood ratio test}
\newacronym{icsi}{ICSI}{imperfect CSI}
\newacronym{iot}{IoT}{Internet-of-Things}
\newacronym{iid}{i.i.d.}{independent and identically distributed}
\newacronym{isac}{ISAC}{integrated sensing and communications}
\newacronym{isr}{ISR}{interference-to-signal ratio}
\newacronym{ieee}{IEEE}{Institute of Electrical and Electronics Engineers}
\newacronym{los}{LoS}{line-of-sight}
\newacronym{lora}{LoRa}{long range}
\newacronym{lti}{LTI}{linear time-invariant}
\newacronym{ls}{LS}{least-squares}
\newacronym{lte}{LTE}{Long-Term Evolution}
\newacronym{lan}{LAN}{local area network}
\newacronym{lsb}{LSB}{least significant bit}
\newacronym{lmi}{LMI}{linear matrix inequality}
\newacronym{m}{m}{meters}
\newacronym{ml}{ML}{maximum-likelihood}
\newacronym{mse}{MSE}{mean square error}
\newacronym{mimo}{MIMO}{multiple-input multiple-output}
\newacronym{mumimo}{MU-MIMO}{multi-user \gls{mimo}}
\newacronym{miso}{MISO}{multiple-input single-output}
\newacronym{mmwave}{mmWave}{millimeter wave}
\newacronym{mmse}{MMSE}{minimum mean square error}
\newacronym{map}{MAP}{maximum a posteriori probability}
\newacronym{mrc}{MRC}{maximum-ratio combining}
\newacronym{mrt}{MRT}{maximum-ratio transmission}
\newacronym{mobc}{MoBC}{monostatic BC}
\newacronym{nmse}{NMSE}{normalized mean square error}
\newacronym{nr}{NR}{New Radio}
\newacronym{np}{NP}{Neyman-Pearson}
\newacronym{nfc}{NFC}{near-field communication}
\newacronym{nlos}{NLoS}{non-line-of-sight}
\newacronym{ofdm}{OFDM}{orthogonal frequency division multiplexing}
\newacronym{ofdma}{OFDMA}{orthogonal frequency-division multiple access}
\newacronym{ota}{OtA}{over-the-air}
\newacronym{ua}{UA}{uncertainty agnostic}
\newacronym{p1}{P1}{Phase \RomanNumeralCaps{1}}
\newacronym{p2}{P2}{Phase \RomanNumeralCaps{2}}
\newacronym{pl}{PL}{path loss}
\newacronym{pana}{PanA}{Panel A}
\newacronym{panb}{PanB}{Panel B}
\newacronym{pls}{PLS}{physical later security}
\newacronym{pgd}{PGD}{projected gradient descent}
\newacronym{ple}{PLE}{path loss exponent}
\newacronym{pcsi}{PCSI}{perfect \gls{csi}}
\newacronym{papr}{PAPR}{peak-to-average power ratio}
\newacronym{pg}{PG}{path gain}
\newacronym{pdf}{pdf}{probability density function}
\newacronym{phy}{PHY}{physical layer}
\newacronym{psd}{PSD}{positive semidefinite}
\newacronym{rcs}{RCS}{radar cross section}
\newacronym{Riss}{RIS}{Reconfigurable intelligent surfaces}
\newacronym{ris}{RIS}{reconfigurable intelligent surface}
\newacronym{riss}{RIS}{reconfigurable intelligent surfaces}
\newacronym{rf}{RF}{radio frequency}
\newacronym{rfid}{RFID}{radio frequency identification}
\newacronym{rms}{RMS}{root mean square}
\newacronym{rss}{RSS}{received signal strength}
\newacronym{rv}{RV}{random variable}
\newacronym{sdma}{SDMA}{space-division multiple access}
\newacronym{sdr}{SDR}{semidefinite relaxation}
\newacronym{sdp}{SDP}{semidefinite programming}
\newacronym{si}{SI}{self-interference}
\newacronym{sic}{SIC}{successive interference cancellation}
\newacronym{sumimo}{SU-MIMO}{single-user \gls{mimo}}
\newacronym{svd}{SVD}{singular value decomposition}
\newacronym{smc}{SMC}{specular multipath component}
\newacronym{snr}{SNR}{signal-to-noise ratio}
\newacronym{sinr}{SINR}{signal-to-interference-plus-noise ratio}
\newacronym{sir}{SIR}{signal-to-interference ratio}
\newacronym{siso}{SISO}{single-input single-output}
\newacronym{simo}{SIMO}{single-input multiple-output}
\newacronym{tdoa}{TDOA}{time-difference-of-arrival}
\newacronym{toa}{TOA}{time-of-arrival}
\newacronym{tdd}{TDD}{time division multiplexing}
\newacronym{tdma}{TDMA}{time-division multiple access}
\newacronym{ue}{UE}{user equipment}
\newacronym{ul}{UL}{uplink}
\newacronym{uhf}{UHF}{ultra high frequency}
\newacronym{ula}{ULA}{uniform linear array}
\newacronym{upa}{UPA}{uniform planar array}
\newacronym{ura}{URA}{uniform rectangular array}
\newacronym{uwb}{UWB}{ultrawideband}
\newacronym{zf}{ZF}{zero-forcing}
\newacronym{qam}{QAM}{quadrature amplitude modulation}
\newacronym{qos}{QoS}{Quality of Service}
\newacronym{wlan}{WLAN}{wireless local area network}
\newacronym{wpt}{WPT}{wireless power transfer}
\newacronym{wrt}{w.r.t.}{with respect to}


%% file: closed_form_BF.tex
\section{Beamforming Design For Zero Interference}
We propose a closed-form, calibration-aware beamforming framework for interference suppression in distributed BackCom systems. The proposed design leverages channel reciprocity to enable coherent operation across distributed APs. Specifically, the transmit precoder is designed to suppress direct-link interference and focus energy toward the BD, whereas the receive combiner is designed to maximize performance by accounting for calibration error statistics and reducing their impact.

\subsection{Transmit Beamforming Design}
To cancel the \gls{dli}, the transmit beamforming vector is designed based on the channel $\bH_\text{R,C}^\trp$. Specifically, the vector $\bx$ should satisfy
$
    \mtr{T}{R} \mtr{H}{D} \mtr{R}{C} \bx = \boldsymbol{0}.
$
As shown in \eqref{eq:modified_rx_signal}, the beamforming vector designed based on the effective channel from readers to CEs cancels the \gls{dli} from CEs to readers due to the reciprocity calibration. 

In addition, we want to focus power on the BD. For this purpose, we utilize the channel $(\mtr{h}{B,C} \mtr{h}{R,B}^\trp)^\trp = \mtr{T}{R} \bhr \bhc^\trp \mtr{R}{C}$. Therefore, we aim to maximize $\norm{\mtr{T}{R} \bhr \bhc^\trp \mtr{R}{C}  \bx}^2$ over $\bx$ which is equivalent to maximizing $\abs{\bhc^\trp \mtr{R}{C}  \bx}^2$. The transmit power constraint is given as $\norm{\mtr{R}{C}{\mtr{T}{C}}^{-1} \bx}^2 \leq P$, which is equivalent to $\norm{\bx}^2 \leq P$.

Our optimization problem can be written as 
\begin{equation}\label{eq:op_mrt_1}
\begin{aligned}
\Pbf:\quad 
\underset{\bx \in \complexset{M}{1}}{\text{maximize}} \quad 
&\abs{\bhc^\trp \mtr{R}{C}\bx}^2 \\
\text{s.t.} \quad 
& \norm{\bx}^2 \leq P,\quad 
\mtr{T}{R}\mtr{H}{D}\mtr{R}{C}\bx = \boldsymbol{0}.
\end{aligned}
\end{equation}

\subsection{Closed-Form Solution of $\Pbf$}
Let the columns of $\bV_0\in\complexset{M}{(M-r)}$
form an orthonormal basis for the null space of
$\mtr{T}{R}\mtr{H}{D}\mtr{R}{C}$, where
$r=\operatorname{rank}(\mtr{T}{R}\mtr{H}{D}\mtr{R}{C})$.
We assume $M>N$, ensuring a nontrivial null space.

Any feasible beamforming vector satisfying 
$\mtr{T}{R} \mtr{H}{D} \mtr{R}{C} \bx = \boldsymbol{0}$ can be written as $\bx = \bV_0 \bz$,
where $\bz \in \complexset{(M-r)}{1}$ is an arbitrary vector.
Substituting into $\Pbf$, the problem reduces to
\begin{equation}
    \underset{\bz}{\text{maximize}} 
    \left| \bhc^\trp \mtr{R}{C} \bV_0 \bz \right|^2 \quad
    \text{s.t.} 
    \quad  \|\bV_0 \bz\|^2 \le P.
\end{equation}
Since $\bV_0$ has orthonormal columns, we have
$
    \|\bV_0 \bz\|^2 = \|\bz\|^2.
$
This is a standard \gls{mrt} problem, whose optimal solution is
$
    \bz^\star
    =
    \sqrt{P}
    \frac{\bV_0^H \mtr{R}{C}^* \bhc^*}{\|\bV_0^H \mtr{R}{C}^* \bhc^*\|}.
$
Therefore, the optimal beamforming vector is
\begin{equation}
    \bx^\star
    =
    \bV_0 \bz^\star.
\end{equation}

\subsection{Receive Beamforming Design}
Considering $\mtr{T}{R} \mtr{H}{D} \mtr{R}{C} \bx = \boldsymbol{0}$, the SINR in \eqref{eq:sinr_reciprocity_avg} becomes
\begin{equation}
\mathrm{SINR}
=
\frac{
\mathbf{u}^H \mathbf{B} \mathbf{u}
}{
\mathbf{u}^H \mathbf{C} \mathbf{u}
},
\end{equation}
where
$
\mathbf{B}
=
\sigma_\gamma^2
\bb \bb^\herm, \bb = \mtr{T}{R} \bhr \bhc^\top \mtr{R}{C} \bx
$
and
$
\mathbf{C}
=
\mtr{A}{D} \mathbf{Q} \mtr{A}{D}^\herm
+
\sigma_\gamma^2 \mtr{A}{BD} \mathbf{Q} \mtr{A}{BD}^\herm
+
\mtr{Q}{w}.
$
Here, $\mathbf{B}$ is positive semi-definite and $\mathbf{C}$ is positive definite due to the presence of noise covariance. 
Note that the matrix $\mathbf{C}$ includes $\mathbf{Q}$, and thus the receive beamformer accounts for calibration error statistics to reduce their effect.
The matrices $\mtr{A}{D}$ and $\mtr{A}{BD}$ are given in Eq. \eqref{eq:AD_and_ABD}, and $j\mtr{T}{R} \diag{ \mtr{H}{D} \mtr{R}{C} \bx} = \boldsymbol{0}$ in $\mtr{A}{D}$.

The SINR is a generalized Rayleigh quotient,
maximized by the principal generalized eigenvector of
$(\mathbf B,\mathbf C)$. Since
$\mathbf B$ has rank one and
$\mathbf C\succ0$, an optimal receive combiner is
\begin{equation}\label{eq:opt_rx_bf}
    \mathbf u_{\mathrm{opt}}=\mathbf C^{-1}\bb.
\end{equation}
The maximum SINR is
$\mathrm{SINR}_{\mathrm{opt}}
=\sigma_\gamma^2\bb^\herm\mathbf C^{-1}\bb$.

%% file: figures/figure_CE_vs_SINR_v2/figure_CE_vs_SINR.tex
\begin{tikzpicture}
\begin{axis}[
    width=0.85\linewidth,
    height=0.65\linewidth,
    grid=both,
    xmin=11,
    xmax=19,
    xtick distance=1,
    xlabel={Number of CEs},
    ylabel={SINR (dB)},
    ymax = 31.5,
    ytick distance=10,
    axis line style={line width=1.2pt},
    tick style={line width=1pt},
    major grid style={line width=0.5pt, draw=gray!50},
    every axis plot/.append style={
        line width=2pt,
        mark size=3pt
    },
    legend cell align=left,
    legend style={
        at={(0.999,0.57)},
        anchor=south east,
        draw=black,
        fill=white,
        font=\small,
        row sep=1pt,
        inner sep=2pt
    },
    legend columns=2,
]

\addplot[
    mark=star,
    mark size=4pt,
    solid,
    color=black,
    forget plot,
] table[
    x index=0,
    y expr=10*log10(\thisrowno{1})
] {figures/figure_CE_vs_SINR_v2/SINR_noError.dat};

\addplot[
    mark=square,
    mark options={solid},
    solid,
    color=matlabred
] table[
    x index=0,
    y expr=10*log10(\thisrowno{1})
] {figures/figure_CE_vs_SINR_v2/SINR_syncErrorComp.dat};

\addplot[
    mark=square,
    mark options={solid},
    dashed,
    color=matlabred
] table[
    x index=0,
    y expr=10*log10(\thisrowno{1})
] {figures/figure_CE_vs_SINR_v2/SINR_syncErrorComp_base.dat};

\addplot[
    mark=o,
    mark options={solid},
    solid,
    color=matlabgreen
] table[
    x index=0,
    y expr=10*log10(\thisrowno{1})
] {figures/figure_CE_vs_SINR_v2/SINR_syncErrorLinear.dat};

\addplot[
    mark=o,
    mark options={solid},
    dashed,
    color=matlabgreen
] table[
    x index=0,
    y expr=10*log10(\thisrowno{1})
] {figures/figure_CE_vs_SINR_v2/SINR_syncErrorLinear_base.dat};

\node[
    anchor=west,
    font=\small,
    fill=white,
    inner sep=1pt
] at (axis cs:13.5,28.5) {Perfect calibration};

\legend{
Complete ($\mathbf{u}_{\mathrm{opt}}$),
Complete ($\mathbf{u}_{\mathrm{bl}}$),
Linear ($\mathbf{u}_{\mathrm{opt}}$),
Linear ($\mathbf{u}_{\mathrm{bl}}$)
}

\end{axis}
\end{tikzpicture}

%% file: figures/figure_calbSNR_vs_SINR/figure_calbSNR_vs_SINR.tex
\begin{tikzpicture}
\begin{axis}[
    width=0.85\linewidth,
    height=0.6\linewidth,
    grid=both,
    xmin=0,
    xmax=60,
    xtick={0,10,20,30,40,50,60},
    xticklabels={
    {\shortstack{0\\57.3°}},
    {\shortstack{10\\18.1°}},
    {\shortstack{20\\5.7°}},
    {\shortstack{30\\1.8°}},
    {\shortstack{40\\0.6°}},
    {\shortstack{50\\0.2°}},
    {\shortstack{60\\0.06°}}
},
    xticklabel style={align=center},
    xlabel={Calibration SNR (dB) / Noise std. dev. $\sigma_\text{cal}$ (degrees)}, 
    ytick distance=10,
    ylabel={SINR (dB)},
    axis line style={line width=1.2pt},
    tick style={line width=1pt},
    major grid style={line width=0.5pt, draw=gray!50},
    every axis plot/.append style={
        line width=2pt,
        mark size=3pt
    },
    legend cell align=left,
    legend style={
        at={(1.1,0.03)},
        anchor=south east,
        draw=black,
        fill=white,
        font=\small,
        row sep=1pt,
        inner sep=2pt
    },
]

\addplot[
    dashed,
    color=black,
    forget plot
] table[
    x index=0,
    y expr=10*log10(\thisrowno{1})
] {figures/figure_calbSNR_vs_SINR/SINR_noError.dat};

\addplot[
    mark=x,
    mark options={solid},
    solid,
    color=matlabred
] table[
    x index=0,
    y expr=10*log10(\thisrowno{1})
] {figures/figure_calbSNR_vs_SINR/SINR_complete_fullCalib.dat};

\addplot[
    mark=x,
    mark options={solid},
    dotted,
    color=matlabred
] table[
    x index=0,
    y expr=10*log10(\thisrowno{1})
] {figures/figure_calbSNR_vs_SINR/SINR_complete_partialCalib.dat};

\addplot[
    mark=triangle,
    mark options={solid},
    solid,
    color=matlabgreen
] table[
    x index=0,
    y expr=10*log10(\thisrowno{1})
] {figures/figure_calbSNR_vs_SINR/SINR_linear_fullCalib.dat};

\addplot[
    mark=triangle,
    mark options={solid},
    dotted,
    color=matlabgreen
] table[
    x index=0,
    y expr=10*log10(\thisrowno{1})
] {figures/figure_calbSNR_vs_SINR/SINR_linear_partialCalib.dat};

\node[
    anchor=west,
    font=\small,
    fill=white,
    inner sep=1pt
] at (axis cs:18,13.9) {Perfect calibration};
\legend{
Complete (Global calib.),
Complete (Local calib.),
Linear (Global calib.),
Linear (Local calib.)
}
\end{axis}
\end{tikzpicture}